\documentclass[11pt]{article}

\usepackage{amsmath,amssymb,amsthm}
\usepackage{geometry}
\usepackage{hyperref}
\usepackage{cite}
\usepackage{bbm}
\usepackage{mathtools}

\title{\large\bf Shocks in the Swampland}

\author{T.~Banks\\[4pt]
\small NHETC and Department of Physics and Astronomy\\
\small Rutgers University, Piscataway, NJ 08854}

\date{}

\begin{document}
\maketitle

\begin{abstract}  
 We review the original holographic model of quantum de Sitter (dS) space, in its modern incarnation.  It does not have a time independent Hamiltonian and the quantum field theoretic (QFT) approximation to it fails to capture most of its degrees of freedom.  The QFT approximation could lead to a time independent Hamiltonian for local physics on a detector for a period of time for which the detector managed to travel in a fixed causal diamond, far from the horizon.  That Hamiltonian would not be the modular Hamiltonian of the dS equilibrium state and would not capture properties of the horizon, like fast scrambling. We use insight from this model to comment on a flurry of recent papers on shock wave calculations of the chaotic properties of the dS horizon.  We present a toy model of a time independent system in which operators in a meta-stable low entropy subsystem do not exhibit the chaotic Lyapunov exponents of the main system.  We examine properties of shock wave solutions in Schwarzschild-de Sitter space-time, which give a hydrodynamic explanation of some of the peculiar behaviors seen in recent papers.
 We also show that heuristic calculations of shock waves on the stretched dS horizon do not show any peculiar behavior if they are interpreted in terms of OTOCs of horizon operators. 
 A speculative appendix relates the long time average behavior of our model of dS space to large $N$ gauge theories on the stretched horizon. The results are similar to conjectures of Susskind\cite{lennydssyk} but have a different physical interpretation.  

\end{abstract}

\tableofcontents

\section{Introduction}
In the year 2000, the author and Fischler\cite{tbwfds} independently proposed the first holographic model of de Sitter (dS) space-time. The idea was to identify the Gibbons-Hawking\cite{gh} entropy with the logarithm of the dimension of a finite dimensional Hilbert space: the empty dS density matrix was postulated to be maximally uncertain.  This idea has resurfaced recently\cite{clpw}\cite{linsuss}. However, sometime later, with Mannelli\cite{tbwflm} we modelled the flat $p = \rho$ FRW cosmology in terms of a time dependent modular Hamiltonian that was a random quadratic form in fermionic oscillators, with a number of oscillators that grew with cosmic time $t$ according to the Covariant Entropy Bound (CEB).  For large $t$ this is approximately a cut-off $1 + 1$ dimensional conformal field theory (CFT) with central charge $c \sim t^2$.  We later realized both that this fit with the seminal work of Carlip and Solodukhin\cite{carlip}\cite{solo} on black holes and that if we just stopped the growth in the number of fermionic variables, the same model gave a good model of dS space with fixed radius.  Since that time, a lot of evidence has accumulated that the CS ansatz is valid for generic causal diamonds for non-negative c.c. and macroscopic diamonds parametrically smaller than the AdS radius for negative c.c. \cite{deboeretal}\cite{VZ2}\cite{BZ}\cite{tbpdds}.  Another key feature of models of dS space was pointed out by Fiol\cite{bfm}: one must implement the fact that localized excitations are low entropy meta-stable subspaces of the Hilbert space.  The resulting model should be called the BFF model of dS space.  

The hypothesis of\cite{tbwfds} was motivated by a body of literature on classical general relativity, which suggested that there was a sort of ``dS no hair theorem" in the sense that a local detector in a future asymptotically dS universe would eventually see nothing but an empty dS universe.  A good reference to this literature can be found in the beautiful paper\cite{gs}, of which we were unaware at the time.  When this was combined with the CEB\cite{fsb} it led naturally to the idea that empty dS space was a maximal entropy equilibrium state.  Other states in the model should tend to decay back to this equilibrium.  Everything we know about dS is consistent with this.  Classical particles localized at the origin shrink the cosmological horizon area by $2\pi m R$.  Their quantum wave functions spread over the horizon in a static time of order $R {\rm ln} (m R)$ .  Independently of that, Gibbons-Hawking radiation makes them random walk away from the origin, so that from the point of view of a geodesic observer, they redshift into the horizon background.  Electric charge localized in the static patch can be neutralized by thermal fluctuations of the compensating charge density on the horizon.  

There are three lessons to be learned from this historical overview.  The first is that there is no theoretical reason to expect a time independent Hamiltonian description of the holographic model of dS space.  A random fermionic Hamiltonian can imitate a CFT and different random Hamiltonians do so equally well.  We can impose a few more geometric constraints on our model\cite{hilbertbundles} but nothing that we calculate with the essentially hydrodynamic tools of gravity can constrain the microscopic model very much.  Thus, time independent Hamiltonians can at best describe the finite lifetimes of specific detectors.  The time-like Killing vector of the dS manifold is a gauge transformation.  There is no corresponding unitary transformation that acts on the physical Hilbert space.  The second lesson is that the classical solutions that are related to the holographic quantum model of dS space are all required to be asymptotically de Sitter in both past and future.  For the purposes of the present note, the most important lesson of the BFF model of dS space was that localized excitations on a geodesic are low entropy states of the system, most of which are black holes and cannot be used as detectors of quantum information.  The chaotic dynamics on the horizon is inaccessible to local measurements, to a large extent.

Recent papers\cite{dsshock} on OTOCs of ``operators dressed to the detector" have ignored most of the lessons of the BFF model. A quick list of the difficulties encountered is
\begin{itemize} 
\item Exponentially growing effects due to recoil when a detector emits a localized object.  This comes from ignoring the fact that a robust detector in dS space must be a system that is both heavy and complex. An elementary particle wave function spreads over the dS horizon in a time shorter than the scrambling time. A real detector has a semi-classical center of mass coordinate, whose trajectory is decohered by the many q-bits that are bound to it. If it is heavy then emission of light particles just moves it from one geodesic (approximately) to another.  The point is that up to a random walk induced by collisions with Gibbons-Hawking particles, its trajectory defines a classical causal diamond that persists for a time that is polynomial in the dS radius in any dimension, and much longer than the scrambling time. It can base its model of the ``scattering amplitudes" it measures (see below) on the geodesic time of that diamond, and will construct a local time independent QFT model.
\item Integration over shock wave solutions of all possible energies causes the eikonal series to diverge and re-summation to be ambiguous.  Some of the shocks lead to big crunches\cite{yingdaniel}.  This is a consequence of ignoring the restriction that the detector lives in a finite dimensional Hilbert space, as does all of dS space according to\cite{tbwfds}. We argued long ago that in order for this hypothesis to be correct one must restrict attention to geometries that are asymptotically dS in both past and future, with the same c.c..  Once one imposes an energy cutoff, both of these problems disappear.
\item The most puzzling feature of the calculations in\cite{dsshock} is the ``time advance" caused by the ``tall" nature of perturbed dS Penrose diagrams.   In previous drafts of this note I remained puzzled by this, but I think the answer is quite simple.  As we'll emphasize below, in the BFF model the microscopic QFT Hamiltonian that describes transient time evolution of operators localized on the detector, has very little to do with the modular Hamiltonian K, which determines the state of the system.  They are however connected by the fundamental relation
\begin{equation} \langle K \rangle_D = \langle K \rangle_0 - 2\pi R \langle H \rangle_D .  \end{equation}  Localized energy near the detector causes an {\it entropy deficit} relative to empty dS space.  This follows from the entropy formula for small Schwarzschild dS black holes and was the motivation for Fiol's quantum mechanical model that led to the BFF model.  {\it But this means that to leading order semi-classical (i.e. hydrodynamic) approximation, modular flow runs time in the opposite direction from the flow of time on the detector world line.}  The calculations of\cite{dsshock} assume that they are dealing with a quantum system with a single Hamiltonian and a single direction of time given by modular flow. This is presumably the reason that the {\it time fold} proposal of\cite{yingdaniel} can fix the problem.

\item The violation of the KMS condition is also explained by the distinction between the local Hamiltonian controlling world line dynamics, and the modular Hamiltonian.  
\end{itemize}

In the second section we present an explicit model of a quantum chaotic system, which can have low entropy meta-stable states analogous to the localized detector states in dS space.  We show explicitly that commutators and OTOCs of operators defined only on the meta-stable states are insensitive to the chaotic behavior of the majority of the degrees of freedom.  We even find a baroque version of the model that exhibits a time advance.  All of these models obey the rules of quantum mechanics of time independent systems.  We have not found a model that exhibits precisely the behavior predicted by the dS shock wave calculations, but these models show that it is not realistic to expect low entropy constrained subsystems of a much larger system, with very different properties than those of the majority of the degrees of freedom, to exhibit the same chaotic behavior as a typical simple probe of the system.

In the third section of this note we'll investigate shock wave solutions in Schwarzschild de Sitter (SdS) space-time, using a hydrodynamic interpretation of the path integral proposed in\cite{gravitohydro}.  This works in a particular gauge and imposes a special treatment of the modes that give rise to the peculiar behavior discovered in\cite{dsshock}.  By treating the bulk excitation hydrodynamically, we avoid the artificial introduction of detectors with unphysical properties. The state described by the SdS solution is not an equilibrium state, so some of the properties assumed in\cite{dsshock} are not applicable. We find no violations of the principles of quantum mechanics, and a tentative explanation of the ``time advance" noticed in previous calculations\footnote{Our explanation might justify the ``time fold" conjecture in\cite{yingdaniel}.} along the lines noted above. We also argue that shock waves involving only Gibbons-Hawking particles, which plausibly measure chaos in the majority of the dS system q-bits, show no unusual behavior. 

In the fourth section we give a brief review of the updated version of the BFF model of dS space.  The main point of this section is to emphasize that the fundamental Hamiltonian evolution is, of necessity, time dependent, and to recall how localized excitations are defined.  We'll point out that Out of Time Ordered Correlators (OTOCs) in this completely unitary and causal quantum mechanical model with a thermal equilibrium state, satisfy neither the KMS condition nor the ``unitarity bounds" invoked in recent work\cite{dsshock}.  We include this section for readers not familiar with the original model, and to update properties of the model that have only recently been understood.  This is not meant to be a detailed exposition, which is planned for a review article in preparation, so key arguments will be sketched rather than worked out in detail.

Finally we'll comment on the recent calculations of shock waves in dS space and discuss the extent to which time independence can be justified.  To be clear from the beginning we believe that violations of the KMS condition should be expected in these calculations if one believes the BFF model, because the effective Hamiltonian that describes local dynamics on the geodesic is not the modular Hamiltonian $K$ that describes the state of the horizon, and because the actual quantum state of the horizon degrees of freedom is acted on by a time dependent element of the large symmetry group of $K$.   

A more model independent version of the same arguments starts from 't Hooft's\cite{thooft} original paper showing that local field theory can only account for a fraction of the total entropy of dS space, a conclusion reinforced by the Schwarschild de Sitter entropy formula.  In addition, the static time translation symmetry of dS space is a gauge symmetry and does not act on the space of physical states.  Time independent evolution can therefore only have a transient meaning, for a tiny class of ``operators dressed to a semi-classical detector traveling on a geodesic for a limited period of time".  We'll argue that for most of the thought experiments discussed in\cite{dsshock} this time is much less than the scrambling time.  In all cases, the relevant measurements are performed on a low entropy constrained subsystem of dS space, and our toy model shows that they have no reason to exhibit the chaotic dynamics of the full system.  Our SdS black hole example shows us the kind of calculation where one can reliably use a time independent Hamiltonian for a localized bulk excitation for times exceeding the dS scrambling time.  To do so one must explicitly choose a gauge that follows the classical trajectory of a large complex bulk object, which can stay far from the horizon of some causal diamond for times that are polynomial in the dS radius.  That trajectory already takes into account ``recoil", and one assumes that it is a small correction to uniform motion.  

In a speculative appendix we argue that the long time averaged dynamics generated by that time dependent symmetry rotation, on time scales much longer than the dS scrambling time, is a $1 + 1$ dimensional large $N$ gauge theory living on the stretched horizon, with gauge group $U(N)$ and massles fermions in the rank $d - 2$ anti-symmetric tensor representation.  This is similar to a conjecture of Susskind\cite{lennydssyk} for $d = 3$, though the physical interpretation is quite different.  This appendix is somewhat peripheral to the main purpose of the article. It is included only because it exploits the mechanism of scrambling through time dependent symmetries of the causal diamond density matrix, which has resolved many issues associated with the BFF model.

\section{A Toy Model}

Consider the Hamiltonian
\begin{equation} H = \sum_{i,j,k,l = 1}^N \psi_i^{\dagger} J_{ijkl}  \psi_j  \psi_k^{\dagger} \psi_l + \mu \sum_{i = 1}^M (\psi_i^{\dagger} \chi_i + h.c.), \end{equation} where $N\gg M \gg 1$ .  The $\psi_i,\chi_j$ are canonical fermions.  The couplings $J_{ijkl}$ are chosen randomly according to the usual rules of the SYK model\cite{SYK}, with a typical energy scale $J$ and we choose $\mu \gg J$ for ease of analysis, though our results are valid for at least a range of finite $\mu /J$.  We will study the system at temperatures of order $J$.  

When $\mu$ is large, $M$ of the SYK fermions hybridize with the $\chi$ fermions to form two species at very high and very low energy compared to the SYK scale.  The low energy modes are filled and decouple from our analysis up to corrections of order $e^{-\beta \mu}$. Their role is mainly to provide a mechanism for violating the charge conservation of heavy fermions. When we speak below about decay of a heavy fermion into the SYK bath, what we really mean is that a heavy light fermion pair, with total energy of order $J$ decays into the SYK bath.  
At thermal equilibrium the SYK system thermalizes.  Commutators of simple operators exhibit chaos, growing with time with the maximal Maldacena-Shenker-Stanford Lyapunov exponent.   

To make an analogy to the measurement of operators on a detector world line in dS space, we instead start from a state where all of the {\it heavy} hybridized fermion states are filled.  Then we define two operators, $O$ and $n_H$.  $n_H$ is the number operator of the heavy fermions.  It is a good diagnostic of the thermal probability of the SYK system to excite the heavy fermion system.  $O$ is a product,$A_{M/2}$  of the annihilation operators of some selection of $M/2$ heavy fermions, plus its hermitian conjugate.  $A_M$ is the product of all heavy fermion annihilation operators. Acting on the completely filled state it reduces its entropy deficit dramatically, but still leaves it far from equilibrium.  It's our stand in for a heavy detector in dS emitting a shell of matter towards the horizon.  

Now consider the state
\begin{equation}   i [n_H (t), O] A_M^{\dagger} | S_{\beta} \rangle , \end{equation} where $| S_{\beta} \rangle$ is a typical state in the thermal ensemble .  At $t = 0$ this is
\begin{equation} i (M/2) A_{M/2}^{\dagger} | S_{\beta} \rangle  .\end{equation}  Its square is $M^2 / 4$.  At time $t$ it is
\begin{equation} i [e^{iHt} n_H e^{- i Ht} A_{M/2}^{\dagger} | S_{\beta} \rangle - O e^{iHT} n_H e^{- i Ht} A_M^{\dagger} | S_{\beta} \rangle] . \end{equation} 
The number of heavy fermions now decays exponentially.  The decay rate $e^{-\Gamma t} $ has nothing to do with the chaotic Lyapunov exponent in SYK dynamics.  It depends on $\mu /J$ and $M/N$, and as long as $N \gg M$ the decay time doesn't depend on $N$ itself.  After the decay time $n_H$ settles down to an equilibrium value of order $e^{-\mu \beta}$ , with small fluctuations.  The state then can be characterized as
\begin{equation} e^{-\mu \beta} i [e^{i H t} | S^{(1)}_{\beta} (t) \rangle  - e^{i Ht} A_{M/2}^{\dagger} | S^{(2)}_{\beta} (t) \rangle , \end{equation} with two, generally different, time dependent equilibrium states.  These two states are clearly orthogonal to each other, so the expectation value of the squared commutator is given by the sum of the two contributions.  The second is smaller by a factor of $e^{- M\mu \beta / 2}$.  So the squared commutator follows an exponential particle decay law, characterized by an exponent $\Gamma (M/N , \mu / J)$, from a value $M^2 / 4$ to $O(e^{-\mu\beta})$.  Not at all what one expects for the commutator of two operators in a chaotic system.

We can calculate the OTOC of these operators in a similar manner
\begin{equation} \langle S_{\beta} A_{M} A_{M/2}^{\dagger} n_H (t) (A_{M/2} + A_{M/2}^{\dagger}) n_H (t) A_M^{\dagger} | S_{\beta} \rangle = \end{equation}
\begin{equation} \langle S_{\beta} A_{M/2} e^{iHt} n_H e^{-iHt} (A_{M/2} + A_{M/2}^{\dagger}) e^{iHt} n_H e^{- i Ht} A_M^{\dagger} | S_{\beta} \rangle = \end{equation}

\begin{equation} \langle S_{\beta} A_{M/2} e^{iHt} n_H e^{-iHt} (A_{M/2} + A_{M/2}^{\dagger}) e^{iHt} n_H e^{- i Ht} A_M^{\dagger} | S_{\beta} \rangle.\end{equation}  The initial value of this expression is $M^2 / 2$.  The bra and ket each decay exponentially to different typical equilibrium states in a time of order $1/\Gamma$.  Once this occurs we get
\begin{equation} e^{-2\mu\beta} \langle S^{(1)}_{\beta} |e^{-iHt} (A_{M/2}^{\dagger} + A_{M/2}) e^{iHt} | S^{(2)}_{\beta} \rangle .\end{equation}  This is of order $e^{- (2 + M/2)\mu\beta}$, which is much smaller than the squared commutator.  Again, this looks nothing like what we expect from simple operators in chaotic models.

We can engineer a baroque version of this model that exhibits a time advance.  Let the $\psi$ and $\chi$ fermions be non-relativistic fields in three dimensional space and subject the $\psi$ fermions to a strong external potential that likes to confine them to the origin, while the $\chi$ fermions are confined by a different potential to a point a distance $D$ from the origin.  These potentials have finite range $\ll D$.  Now introduce a Coulomb potential under which both kinds of fermion are positively charged.  The strong short range potentials nonetheless make their local configurations stable.  The point is that the operator $O$, which acts to annihilate half of the heavy fermions, weakens the Coulomb potential repelling the SYK fermions from the place where the heavy fermions are trapped.  So the frequency with which the SYK fermions can induce a heavy fermion decay will be increased by the action of the operator $O$, advancing the rate at which the operator $n_H$ registers a response.  This is the kind of ``time advance" seen in the dS shock wave calculations, though obviously the details are quite different.  

We can also calculate a commutator squared of operators that initially commute, a setup more analogous to the conventional situation for diagnosing quantum chaos.  We choose those to be two particular heavy fermion number operators $n_1$ and $n_2$. Their commutator vanishes at $t = 0$.  At finite time we have
\begin{equation} \langle S_{\beta} | A_M ([n_1 (t), n_2 (0)])^2 A_M^{\dagger} | S_{\beta} \rangle = \end{equation} 
\begin{equation} \langle S_{\beta} | A_M e^{iHt} n_1 e^{-iHt} n_2 e^{iHt} n_1 e^{-iHt} n_2 A_M^{\dagger} | S_{\beta} \end{equation}

\begin{equation} - \langle S_{\beta} | A_M e^{iHt} n_1 e^{-iHt} n_2 e^{iHt} n_1 e^{-iHt}  A_M^{\dagger} | S_{\beta} \end{equation}
\begin{equation} - \langle S_{\beta} | A_M n_2 e^{iHt} n_1 e^{-iHt} e^{iHt} n_1 e^{-iHt} n_2 A_M^{\dagger} | S_{\beta} \end{equation}
\begin{equation} + \langle S_{\beta} | A_M n_2 e^{iHt} n_1 e^{-iHt} n_2 e^{iHt} n_1 e^{-iHt}  A_M^{\dagger} | S_{\beta} \end{equation}
Here $| S_{\beta} \rangle$ is a typical thermal state with all very low energy hybrid fermion levels filled. We've used the fact that $n_2^2 = n_2$.  When either $n_i$ acts on the state $A_M^{\dagger} | S_{\beta} \rangle $ it gives $1$ times that state with probability $(1 - e^{-\beta\mu}/M)$.  The second term is the probability that that particular heavy fermion state was filled in $| S_{\beta} \rangle$.  When $e^{- i H t}$ acts on this state, it decays in a time $\Gamma^{-1}$ to some different typical thermal state with exponentially small probability of occupation by any of the $M$ heavy fermions.  We that the two positive terms and one of the negative terms in the squared commutator expectation value asymptote to something of order $\frac{e^{-2\beta\mu}}{M^2}$ while the remaining negative term is of order $\frac{e^{-\beta\mu}}{M}$ .  The commutator is an anti-Hermitian operator, so this is consistent with positivity. So the absolute value of this term rises from zero and asymptotes to a constant value, which is very small if $\mu \gg J$ and/or $M \gg 1$.  The time scale for this behavior depends on $M/N$ and $\mu/J$ but not on the value of $N$ itself, and the bulk Lyapunov exponent appears nowhere in this correlator.  

\section{A Hydrodynamic Approach to OTOCs in dS Space}

Although our first reaction to the calculations in\cite{dsshock} was to imagine that they were a consequence of trying to follow an inadequate model of the quantum dynamics of dS space, it is correct that gravitational path integrals can reproduce important features of quantum gravity. In this section, we will follow the interpretation of gravitational path integrals proposed in\cite{gravitohydro}.  In the Hilbert Bundle formulation of quantum gravity reviewed below, gravitational dynamics is done in a discrete bundle of Hilbert spaces over the space of time-like geodesics on a background solution of Einstein's equations. The Hilbert bundle provides a non-isometric embedding of the dynamics along all geodesics into the dynamics along any single one.  The principles of Jacobson\cite{ted95},Carlip\cite{carlip}, and Solodukhin\cite{solo}, provide the ingredients for a theory of fluctuating hydrodynamics along any given geodesic, which is just a Euclidean path integral for Einstein's equations in the proper time of that geodesic\footnote{As in Kac's derivation of the path integral for diffusion, the ``imaginary" time in the equation is the real time of the system.}.  Because the geodesic is fixed, the $l=1$ modes of the fluctuating gravitational field, which move the geodesic, are not physical in this path integral.  

In order to study a system with a hydrodynamic description, we will study a black hole in dS space.  Instead of following its propagation along a geodesic we will follow it along its actual trajectory, in principle taking into account recoils from emitting Hawking particles and absorbing Gibbons-Hawking particles.  We do this to avoid one of the criticisms we have leveled against most of the calculations in\cite{dsshock}. Recoils quickly push the black hole onto a ``different geodesic" and since geodesics separate from each other exponentially fast in dS space, it approaches the original cosmological horizon exponentially quickly.  On the other hand, the black hole's center of mass is a very good classical variable, decohered by its vast number of internal q-bits, and in its own frame it travels with constant velocity up to small Brownian jitter.  Thus, the time it takes to exit the horizon is polynomial in the dS radius, much longer than the scrambling time. During that period, we can refer its internal clock to the mathematical clock of the geodesic in that diamond and we have a time independent description of its dynamics.  

It's when we go to the Euclidean section of the Schwarzschild-dS (SdS) manifold that we see the key piece of physics that was missing in\cite{dsshock}.  The Euclidean section is singular because the system is not at thermal equilibrium at a single temperature.  The physical meaning of this has been understood for a long time and the correct treatment of it in the Euclidean path integral appears in\cite{MvdSV}\cite{DraperFarkas1}\cite{DraperFarkas2}.

The black hole is of course only meta-stable and decays back to the empty dS equilibrium.  The interesting OTOC to compute is one in the transient {\it steady state} in which the black hole is decaying, but also absorbing Gibbons-Hawking radiation from the horizon.  The analog of the processes computed in\cite{dsshock} is the quantum interference between emission of a Hawking particle and absorption of a Gibbons-Hawking particle, on time scales of order the dS scrambling time but much less than the black hole evaporation time or the time it takes the black hole to random walk to the horizon.  For suitable values of $MR$, it's easy to arrange this.   It's a little harder to imagine a robust semi-classical detector that could orbit the black hole and actually measure these correlation functions, which are in principle local events on the black hole horizon.

An issue that arises immediately, even before doing a calculation, is that black holes are fast scramblers, so that information about where the Hawking particle was emitted gets lost in much less than a dS scrambling time, since we'll always be interested in the limit $R_s \ll R$.  We can perhaps think of this as a justification for only considering spherically symmetric emissions, as in\cite{yingdaniel}.

\subsection{The sign of the lowest partial wave shock is the first law}
\label{sec:sign}

Write a static metric with a Killing horizon in Kruskal coordinates $x^\pm$, with transverse metric $B(x^+x^-)\,ds_Y^2$, and glue two copies across $x^-=0$ with a null shift $x^+\to x^+ + X^+(y)$. Einstein's equations with a null source $T_{--}=T_-(y)\,\delta(x^-)$ reduce to \cite{dsshock}
\begin{equation}
\left[-\frac{A(0)}{2B(0)}\nabla_Y^2-\frac{d-2}{2}\frac{B'(0)}{B(0)}\right]X^+(y)=8\pi G_N\,T_-(y).
\label{eq:shock}
\end{equation}
The Laplacian is positive on $\ell\ge1$ harmonics. The second term acts on all harmonics equally and controls $\ell=0$. Its sign depends only on whether the transverse area grows or shrinks as one moves from the horizon into the static region:
\begin{center}
\begin{tabular}{lccccc}
\hline
Horizon & $r$ into static region & $B'(0)$ & $\ell=0$ coefficient & positive null energy & first law\\
\hline
black hole & increases & $<0$ & $>0$ & delay & $dM=+T_b\,dS_b$\\
cosmological & decreases & $>0$ & $<0$ & advance & $dM=-T_c\,dS_c$\\
Nariai ($r_b\to r_c$) & nearly constant & $\to0$ & $\to0$ & neither & $T_b=T_c$\\
\hline
\end{tabular}
\end{center}
In pure dS without an observer the $\ell=1$ operator vanishes identically: those shocks are pure gauge. With an observer they become its recoil as shown in some of the papers in\cite{dsshock}. The $\ell\ge2$ modes have the ordinary sign, so at small impact parameter the shock is a delay even on the cosmological horizon; only the angular average is an advance.

The first-law interpretation is immediate in the present framework. A quantum of static energy $E$ inside a diamond is a constraint freezing $\sim\beta_c E$ of the horizon degrees of freedom, so the diamond's entropy falls by $\beta_c E$. When the quantum leaves through the cosmological horizon those degrees of freedom are released and the horizon area grows; at a black hole horizon the bookkeeping has the opposite sign. The $\ell=0$ shock is the geometric record of this entropy flow: the time advance is the statement that, for the cosmological horizon, localized energy is an entropy deficit. Quantum mechanically, the two signs reflect whether the observer's clock runs the horizon degrees of freedom forward or backward in their own modular time; we return to this in Section~\ref{sec:qm}.

In the Nariai limit the two horizons are in equilibrium, the Euclidean geometry is the smooth $S^2\times S^2$, and the $\ell=0$ coefficient vanishes on both horizons. For intermediate masses both the $\ell=0$ coefficients and the Euclidean conical singularity of Section~\ref{sec:sds} measure the departure from that equilibrium.

\subsection{Which shock modes the hydrodynamic gauge integrates over}
\label{sec:modes}

In our gauge the hydrodynamic variables are the traceless transverse metric $h_{ab}$ on the maximal-area surface of each diamond in a nest along a fixed time-like trajectory, and its conjugate $\pi^{ab}$. The constraint $h^{ab}K_{ab}=0$ means the trace of $h$ has no conjugate momentum; the area changes only because the extremal surface moves. The null shift $X^+(y)$ decomposes as follows:
\begin{center}
\begin{tabular}{p{1.3cm}p{4.2cm}p{4.3cm}p{3.6cm}}
\hline
Harmonic & Geometric meaning of & This paper's gauge & 
The papers by Chen {\it et. al.} (CSTY) and Kolchmyer and Liu (KL) in\cite{dsshock}\\
\hline
$\ell=0$ & total horizon area, i.e.\ $\langle K\rangle$ & fixed by the first-law constraint & integrated, wrong-sign 't~Hooft action\\
$\ell=1$ & displacement of the bifurcation surface; change of geodesic & fixed by the choice of geodesic (another fiber of the Hilbert bundle) & lifted by the observer; integrated as coherent recoil\\
$\ell\ge2$ & shape of the transverse geometry & integrated, positive kernel & integrated, positive kernel\\
\hline
\end{tabular}
\end{center}
These are the Lorentzian counterparts of the $d+2$ modes responsible for Polchinski's phase of the sphere partition function, which the same gauge removes.

\paragraph{$\ell=1$: no coherent recoil.}
A real detector is macroscopic, and its center of mass is decohered by entanglement with its constituents. Its recoil is a classical stochastic displacement driven by Gibbons--Hawking quanta, not a coherent superposition of trajectories. In our gauge this is automatic: the geodesic is fixed and departures from it are classical noise. The pure-recoil series in $(e^t/m)^2$, which drives the violation of the Lyapunov bound in some of the papers in \cite{dsshock}, is absent, as is the recoil-limit Stokes phenomenon of CSTY, which arises from light-cone branch points created by coherent recoil.

\paragraph{$\ell=0$: a constraint, not a fluctuation.}
Not integrating $\ell=0$ does not delete it. For a black hole the eikonal kernel $h(\Omega)$ is positive at every impact parameter, which is what makes the regularized OTOC decrease. If we remove its $\ell=0$ part, the remainder has zero mean, so it is negative somewhere. In the regularized configuration each impact parameter contributes roughly $e^{-x\,h(\Omega)}$ with $x\propto G_N e^{\kappa t}$, and Jensen's inequality gives
\begin{equation}
\big\langle e^{-x\,h(\Omega)}\big\rangle_\Omega\ \ge\ e^{-x\langle h\rangle_\Omega}=1
\qquad\text{when }\langle h\rangle_\Omega=0,
\end{equation}
so the OTOC would increase even for black holes. The $\ell=0$ response is required for positivity. What our choice of gauge changes is the  status of this mode: it is the deterministic response demanded by the first law, with coefficient $+\beta_b$ at a black hole horizon and $-\beta_c$ at a cosmological horizon, not a mode integrated with a wrong-sign Gaussian. At first order in $G_Ne^{\kappa t}$ the two agree, so the first-order advance survives; Section~\ref{sec:qm} discusses its meaning.

\paragraph{Unbounded shock energies and the re-summation ambiguity.}
The ambiguity between re-summations comes from allowing shocks of arbitrarily high energy. This is a defect of the detector model of \cite{clpw}, adopted by all of these papers: the CLPW clock Hamiltonian is bounded below but not above. Harlow and Zhao \cite{yingdaniel} showed that this admits static-patch energies large enough to produce Big Crunch geometries, which cannot occur in a theory of stable dS space, and certainly not if we hypothesize a finite dimensional Hilbert space. They appear in the calculations of \cite{dsshock} only because the detector model has an unbounded energy spectrum. 

The connection to the ambiguity in CSTY is direct. The $n$-th term of the eikonal series involves the $n$-th moments $\Upsilon^n$ of the null momenta in the operator wavefunctions (CSTY). These grow like $((n/2)!)^2$, so even after dividing by $n!$ the terms grow factorially, entirely because of the large-momentum tail. Positive coefficients with factorial growth produce the Borel singularity on the positive axis, hence $\mathcal{F}_{12}\neq\mathcal{F}_{14}$. In stable dS the energy in a static patch is bounded: its entropy deficit cannot exceed $S_{dS}$, so $E\lesssim E_{\max}$ with $\beta_c E_{\max}\sim S_{dS}$, of the order of the Nariai mass. Cutting off the momentum integrals at the corresponding scale bounds the $n$-th moment by a constant times $p_{\max}^n$, so the $n$-th term is bounded by $(c\,p_{\max}^2G_Ne^{\kappa t})^n/n!$. The series converges, the OTOC is an entire function of $G_Ne^{\kappa t}$, and $\mathcal{F}_{12}=\mathcal{F}_{14}$. The ambiguity is a property of the detector model, not of de Sitter space.

\subsection{The nearest well-posed problem: a small black hole in dS}
\label{sec:sds}

The closest hydrodynamic analog of a detector OTOC is the interference between Hawking emission from a small black hole and its absorption of a Gibbons--Hawking quantum. For $R_s\ll R$ in $d=4$, $T_s=1/4\pi r_b\gg T_c\simeq1/2\pi R$. A Euclidean continuation of Schwarzschild--de Sitter (SdS) can smooth only one horizon, leaving a conical singularity at the other. Treated as a constrained instanton, the cone gives an action $-(S_b+S_c)$ \cite{MvdSV}; alternatively the singular horizon can be excised and replaced by a boundary, or the cone traded for a jump in the local temperature \cite{DraperFarkas1,DraperFarkas2}. Both compute the number of states of a constrained configuration, $e^{S_b+S_c}=e^{S_{dS}-\Delta S}$: the entropy-deficit principle, with the black hole a constrained subspace of the empty-diamond ensemble. Neither prescribes a real-time correlator.

The physical state is the SdS analog of the Unruh state: modes coming in from the cosmological horizon are thermal at $T_c$, modes coming out of the black hole thermal at $T_s$, each filtered by greybody factors $\Gamma_\omega$. Hydrodynamically this is two systems, with $S_s\propto A_s/4G_N$ and $S_c\propto A_c/4G_N$, each in local equilibrium, coupled through a few low-$\ell$ radiation channels. The state is regular on both future horizons and persists until evaporation, on the timescale $R_s^3/L_P^2$. By the theorem of Kay and Wald \cite{KayWald}, no stationary Hadamard state is regular on both bifurcate horizons when $\kappa_b\neq\kappa_c$, so no single-temperature Euclidean state is correct.

The two interfering processes are time reverses of each other. Per mode,
\begin{equation}
\frac{\Gamma_\omega\,n_b(\omega)\,[1+n_c(\omega)]}{\Gamma_\omega\,n_c(\omega)\,[1+n_b(\omega)]}
=e^{\omega(\beta_c-\beta_b)}=e^{\Delta S_{\rm tot}},
\end{equation}
where $\Delta S_{\rm tot}$ is the total entropy produced when energy $\omega$ moves from the black hole to the cosmological horizon.

The conical singularity has a natural interpretation. Let $Q$ be the energy transferred from the black hole to the cosmological horizon in time $t$. Its generating function $\chi_t(\lambda)=\langle e^{i\lambda Q}\rangle$ obeys the Gallavotti--Cohen symmetry \cite{GallavottiCohen}, as one checks from the Levitov--Lesovik form of the full counting statistics \cite{LevitovLesovik}:
\begin{equation}
\chi_t(\lambda)=\chi_t\!\left(-\lambda+i\,\Delta\beta\right),\qquad \Delta\beta=\beta_c-\beta_b .
\end{equation}
At $\lambda=i\Delta\beta$ the insertion $e^{-\Delta\beta Q}$ shifts the effective temperature of one reservoir onto that of the other; by energy conservation it does not matter which. We conjecture that both conical geometries describe this fictitious uniform-temperature ensemble at the Gallavotti--Cohen dual point rather than the physical steady state at $\lambda=0$: a conical defect at a horizon is a counting-field insertion $e^{-\Delta\beta\times(\text{energy through that horizon})}$. This explains why the static entropy counting is right while real-time cross-correlators are wrong.

\subsection{The steady-state OTOC at leading order}
\label{sec:sdsotoc}

Let $V$ create or detect an ingoing Gibbons--Hawking quantum absorbed by the black hole, and $W(t)$ an outgoing Hawking quantum at time $t$. Near the black hole horizon the shock of the ingoing quantum shifts the outgoing one:
\begin{equation}
F(t)=\big\langle e^{i\delta}\big\rangle,\qquad
\delta\simeq c_0\,G_N\,\omega_{\rm in}\,\omega_{\rm out}\,e^{\kappa_b t},
\end{equation}
averaged over the spectral weights of the two quanta in the state, with $c_0=O(1)$ an angular factor. In Carlip--Solodukhin language this is the large-$c$ Virasoro result for the black hole system: the deviation is $\propto h_{\rm in}h_{\rm out}/c_b$ with $h\propto\omega/2\pi T_b$ and $c_b\propto S_b$, and since $G_N\omega\omega'\sim(\omega/T_b)(\omega'/T_b)/S_b$ the two descriptions agree.

The ingoing weight is $\Gamma_\omega n_c(\omega)$ with $\Gamma_\omega\simeq4(r_b\omega)^2$ for the s-wave at $\omega r_b\ll1$, so
\begin{equation}
\langle\omega_{\rm in}\rangle=\frac{\int_0^\infty x^3/(e^x-1)\,dx}{\int_0^\infty x^2/(e^x-1)\,dx}\,T_c
=\frac{\pi^4/15}{2\zeta(3)}\,T_c\approx2.70\,T_c ,
\end{equation}
while $\langle\omega_{\rm out}\rangle=a\,T_b$ with $a=O(1)$ set by the full greybody spectrum. Absorption is rare, at a rate $\simeq(4\zeta(3)/\pi)\,r_b^2T_c^3\sim r_b^2/R^3$, so the OTOC is conditioned on an absorption event.

There are two growing channels, one per time ordering. Absorption followed by emission scrambles at the black hole horizon with the ordinary sign; emission followed by absorption scrambles at the cosmological horizon, where the $\ell=0$ shock has the advance sign. Both share one logarithm:
\begin{equation}
\mathcal{L}=\ln\frac{1}{G_N\,T_b\,T_c}\simeq\ln S_b+\ln\frac{R}{r_b},\qquad
t_*^{(b)}\simeq\frac{\mathcal{L}}{\kappa_b}=2r_b\,\mathcal{L},\qquad
t_*^{(c)}\simeq\frac{\mathcal{L}}{\kappa_c}=R\,\mathcal{L}.
\end{equation}
The extra $\ln(R/r_b)$ in $t_*^{(b)}$ is physical: the absorbed quanta carry energy $T_c$ rather than $T_b$, so their shocks need additional boost time to reach Planckian strength.

Single-temperature continuations fail as follows:
\begin{center}
\begin{tabular}{p{3.4cm}p{2.4cm}p{3.2cm}p{2.4cm}p{3.2cm}}
\hline
State & exponent & $t_*^{(b)}$ & absorption rate & other horizon\\
\hline
steady state & $\kappa_b$ & $\kappa_b^{-1}[\ln S_b+\ln(R/r_b)]$ & $\sim r_b^2/R^3$ & regular\\
period $\beta_b$ & $\kappa_b$ & $\kappa_b^{-1}\ln S_b$ & too large by $\sim(R/r_b)^3$ & $\langle T_{UU}\rangle$ divergent, $\propto T_b^4-T_c^4$\\
period $\beta_c$ & inconsistent with chaos bound at $\beta_c$ & not controlled & Hawking emission absent & Boulware-like divergence where the shock acts\\
\hline
\end{tabular}
\end{center}
The $\beta_c$ continuation fails qualitatively: the Lorentzian blueshift still gives growth $e^{\kappa_bt}$, while a state thermal at $\beta_c$ requires $\lambda\le2\pi/\beta_c=\kappa_c<\kappa_b$. Detector calculations that assign the detector the single dS temperature are the analog of this case, with the detector's internal dynamics playing the role of the black hole.

\subsection{What ordinary quantum mechanics constrains}
\label{sec:qm}

The argument of \cite{MSS} rests on two facts about a KMS state: the regularized function $f(t)=\mathrm{Tr}\big(yVyW(t)yVyW(t)\big)$, $y=\rho^{1/4}$, is analytic in a strip, and Cauchy--Schwarz bounds $|f|$ on the strip edges by the same factorized value it takes at the center. Both the sign constraint and the rate bound follow from this equality of edge and center. The steady state above is approximately a generalized Gibbs state, $\rho\approx e^{-\beta_bH_b-\beta_cH_c}$, built from the energies of scattering states originating at each horizon, with $[H_b,H_c]\approx0$. Then $f$ is analytic for $|\mathrm{Im}\,t|<\beta_b/4$. With $W$ in the black hole sector and $V$ in the cosmological sector, the factorized two-point functions at the center are independent of the imaginary shift, but on the edges Cauchy--Schwarz evaluates them away from their symmetric points, where thermal two-point functions are larger. The edge bound is $|f|\le K$ with $K>1$ unless $\beta_s=\beta_c$, and $K-1=O(1)$ for a small black hole. A perturbatively small increase at the center is therefore allowed, and since $f\approx1$ lies inside a disk of radius $K$, the Schwarz--Pick step gives no rate bound for small deviations either. What remains is positivity of $C(t)=\langle|[W,V]|^2\rangle$, satisfied by both channels since $C$ is second order in the eikonal phase and independent of its sign.

Most soft Gibbons--Hawking quanta are reflected by the black hole potential, since $\Gamma_\omega\sim(R_s \omega)^2\ll1$. An ingoing quantum and a reflected one are both thermal at $T_c$ and scatter through the cosmological-horizon shock, and for this pair the first-order $\ell=0$ advance makes the regularized OTOC increase, as in CSTY, with the black hole in the role of the observer. The empty-diamond state is the Carlip--Solodukhin state, with $\langle K\rangle=(\Delta K)^2=A/4G_N$: a genuine density matrix whose modular flow acts semiclassically on bulk operators as static time translation with $\beta=2\pi R$ \cite{BisognanoWichmann}. Every premise of \cite{MSS} therefore holds for modular-flowed operators. (The ensemble actually used in CSTY, Boltzmann factors of total period $2\pi$ with the average observer mass fixed by hand, is the single-temperature constrained ensemble whose analog failed in Section~\ref{sec:sdsotoc}.)

The difference between scrambling in black holes and on the dS horizon is not in the entropy change. Absorbing a quantum increases the entropy of either horizon: the black hole and the cosmological horizon are both ordinary systems, with $dS_b=\beta_b\,dE_b$ and $dS_{\rm hor}=\beta_c\,dE_{\rm hor}$, $\beta_b,\beta_c>0$, and in its own variables each scrambles in the ordinary way. The difference is in how the time evolution operator we define acts on the degrees of freedom that do the scrambling.

The black hole's energy is part of the energy the a bulk detector orbiting the hole measures. By Gauss's law the hole is inside any surface surrounding the detector's region, so $H_{\rm obs}=H_{\rm out}+H_b$, and evolution in the detector's time runs the black hole's degrees of freedom forward under their own Hamiltonian. For the cosmological horizon the bookkeeping is reversed. Localized energy in a diamond is an entropy deficit of its horizon: on the states that make up the diamond, $K_{\rm bulk}+K_{\rm hor}$ is fixed. On those states evolution by $H_{\rm obs}\propto K_{\rm bulk}$ is evolution by $-K_{\rm hor}$: the detector's clock runs the horizon degrees of freedom backward in their own modular time.

This fixes the sign of the OTOC. At late times $W(t)$ has been scrambled out of the bulk subalgebra into the horizon degrees of freedom. The observer's regularized OTOC inserts $\rho^{1/4}\propto e^{-\beta H_{\rm obs}/4}$, which acts on those degrees of freedom as $e^{+\beta K_{\rm hor}/4}$. The observer's regularized configuration is therefore the horizon's own regularized configuration displaced by $i\beta/2$ around the thermal circle. For a maximally chaotic system the first growing term is proportional to $e^{(2\pi/\beta)(t+i\beta/2)}=-e^{2\pi t/\beta}$, so the decrease that the horizon obeys in its own regularization appears as an increase in the detector's. This is the content of the negative $\ell=0$ coefficient of Section~\ref{sec:sign}; in the eikonal formula it is the relative phase $e^{i\pi}$, arising from the anti-alignment of the detector's clock with the horizon's modular flow rather than from any anomalous dynamics of the horizon. For the black hole the two are aligned and the sign is ordinary.  This is presumably related to the {\it time folds} of\cite{yingdaniel}.

No principle of quantum mechanics is violated. The bound of \cite{MSS} holds for the horizon's own dynamics. The apparent violation requires two assumptions that both fail: that $W(t)$ remains in the bulk subalgebra, whose modular flow is the observer's time translation, and that the detector's clock is the forward modular flow of the degrees of freedom doing the scrambling. In the small-black-hole geometry both alignments occur at once: the black hole channel of Section~\ref{sec:sdsotoc} is aligned with the detector's clock and shows a delay, while the cosmological channel is anti-aligned and shows an advance. The time advance is thus a diagnostic of the entropy-deficit constraint.

\subsection{Scrambling on the stretched horizon}
\label{sec:stretched}

The OTOCs discussed so far involve operators that change the thermodynamic state of a diamond. Here we consider the opposite case: scrambling among the stochastic fluctuations of the horizon itself, in its equilibrium state. Kruskal coordinates on dS space are
\begin{equation}
ds^2=-\frac{4R^2}{(1-uv)^2}\,du\,dv+R^2\left(\frac{1+uv}{1-uv}\right)^2 d\Omega^2_{d-2},
\end{equation}
and the horizons of the two causally disjoint static patches are $u=0$ and $v=0$. We want the eikonal phase for the interaction of two shocks,
\begin{equation}
T_{vv}=p_v\,\delta(v)\,\delta(\Omega,\Omega_2),\qquad
T_{uu}=p_u\,\delta(u)\,\delta(\Omega,\Omega_1),
\end{equation}
which is
\begin{equation}
\delta_{\rm eik}=c_d\,\frac{G}{R^{d-2}}\,p_u\,p_v\,F(\Omega_1,\Omega_2),
\label{eq:eikstretched}
\end{equation}
where $F$ is the Green's function of the shock operator in (\ref{eq:shock}) on $S^{d-2}$.

That operator has $\ell=1$ zero modes, corresponding to gauge transformations of the dS metric, which are projected out. It also has a negative eigenvalue on $\ell=0$, the constant term discussed in Section~\ref{sec:modes}. In the present setting this eigenvalue plays no role, for a reason worth stating precisely. We are describing a typical state of the empty-horizon ensemble, whose entropy fluctuates by $\sim\sqrt{S}$. Following Jacobson \cite{ted95}, the entropy current is proportional to the Einstein tensor, so on the stretched horizon $R_{mn}-\frac12 g_{mn}R$ is a fluctuating stochastic variable, and the shocks are collisions between two of these fluctuations. Fluctuations at fixed total area have no $\ell=0$ component: a localized positive fluctuation is accompanied by compensating fluctuations elsewhere on the horizon. The sources therefore never excite $\ell=0$, and the sign of the kernel there is irrelevant. This is consistent with the gauge statement that the total area is fixed by a constraint rather than integrated. It differs from the situation of Section~\ref{sec:modes}, where a positive localized null energy, a quantum entering or leaving the diamond, does carry an $\ell=0$ component and does change the thermodynamic state. What matters here is how rapidly two localized perturbations at widely separated points on the horizon come to influence each other.

The stretched horizon is the region between the horizon and the hyperbola $uv=\epsilon^2$, with $\epsilon$ of order the Planck length. On it we write
\begin{equation}
u=\epsilon\,e^{2\pi t/\beta}=\epsilon\,e^{t/R},\qquad v=-\epsilon\,e^{-t/R},\qquad \beta=2\pi R .
\end{equation}
For two perturbations separated by relative time $t$, the eikonal phase (\ref{eq:eikstretched}) grows as $e^{t/R}$, with Lyapunov exponent $2\pi/\beta=1/R$. It reaches order one at
\begin{equation}
t_*\simeq R\,\ln\frac{R^{d-2}}{c_d\,G\,p_u\,p_v\,F}.
\end{equation}
The colliding energies enter inside the logarithm. Measured directly on the stretched horizon they are of order one in Planck units, the dimensionless Kruskal momenta are $O(1)$, and $t_*\simeq R\ln(R^{d-2}/G)\sim R\ln S$, the dS scrambling time. From the point of view of a detector on a geodesic, which cannot actually observe this collision without drastically affecting the system, the energies are redshifted to $\sim1/R$; this changes the argument of the logarithm by an order-one factor relative to the large logarithm, consistent with the scrambling time $t_*^{(c)}$ of Section~\ref{sec:sdsotoc}. The angular dependence of $F$ is likewise an order-one correction to the large logarithm. Since the overall coefficient of the logarithm is not fixed by this computation, the detailed angular dependence is not significant.

This computation shows standard chaotic dynamics on the equilibrium horizon, with the Lyapunov exponent and scrambling time where one expects them. The analogous calculation for a black hole, done with the correct steady-state boundary conditions for a black hole in dS, is the subject of Sections~\ref{sec:sds} and~\ref{sec:sdsotoc}. The result is not consistent with hyperfast scrambling in dS space \cite{hyperfast}. That idea came from identifying the logarithm in the scrambling time of $N$ q-bits with the logarithmic approach to a horizon in the time coordinate of a detector that stays outside it. But that logarithm appears in two-point functions, which diagnose thermalization rather than scrambling. The calculation of \cite{ss} shows definitively that scrambling times are associated with OTOCs, and illustrates both fast and ballistic scrambling for large AdS black holes.

Finally, the calculations of \cite{dsshock} differ from the present one in exactly the way discussed at the start of this section. They model local measurements on a geodesic, which probe only a constrained, low-entropy subsystem of dS space, whereas here we follow local perturbations directly on the horizon in its equilibrium state. The model of the previous section shows that measurements on such a subsystem need not exhibit the properties of the equilibrium system.

\section{The BFF Model as a Hilbert Bundle}

Algebraic Quantum Field Theory (AQFT) is usually thought of as an assignment of a Type $III_1$ von Neumann factor to each causal diamond in a maximally symmetric space-time, with a preferred cyclic and separating ``vacuum state" on the separable Hilbert space whose algebra of bounded operators contains all of these factors.  For each time-like geodesic in the space-time we can assign a nested sequence of these algebras to each nested sequence of proper time intervals.   We can piece together the modular flows inside each diamond to make a {\it time dependent} flow which always maps the operator algebra accessible to a detector during some interval of proper time, into itself. So we can recast AQFT as a Bundle of Algebras over the space of time-like geodesics on a maximally symmetric space-time, with a time dependent evolution operator along each geodesic.  The different flows are compatible with each other because the global structure of field theory correlators guarantees that the quantum information on causal diamonds inside the overlap between any two other diamonds is always compatible.  

The results of\cite{ted95}\cite{carlip}\cite{solo}\cite{BZ}\cite{tbwflm}\cite{fsb} motivate a conjecture of a regularized version of this structure for QG in these space-times, in what we will call the {\it empty diamond state}, the analog of the QFT vacuum. We will call $A_{\diamond}$, the ``area" of a diamond, the maximum $d - 2$ volume of a leaf in a null foliation of its boundary and postulate a finite dimensional operator algebra (equivalently a Hilbert space) with dimension determined by the CS-principle
$c_{\diamond} = \frac{3}{\pi} \frac{A_{\diamond}}{4G}$.  The dimension is finite because we postulate a UV cutoff on the diamond's CFT, corresponding to the place where the CS arguments break down.  An estimate of where that cutoff is may possibly be gleaned from the model of\cite{tbwflm}, which derives the CFT from a more general random Hamiltonian in the limit of large area.  The bundle of algebras can now be called a Hilbert Bundle, because there is a unique irreducible representation of the algebra of finite dimensional matrices in a Hilbert space.

The analog of time dependent modular flow is a unitary embedding of the Hilbert space of diamond with proper time $t$ into one with proper time $t + L_P$, with time dependent Hamiltonian
\begin{equation} H(t) = (t + L_P)^{-1} [L_0 (t + L_P) - L_0 (t) + h(t)] . \end{equation}
$h(t)$ is an element of the Lie algebra of the symmetry group of $L_0 (t + L_P) $ and we'll describe it in more detail below.  

Apart from the fact that the operator algebras are finite dimensional, this formalism differs from AQFT in that even a regularized version of QFT would have entropy that scaled like the volume of some space-like surface whose domain of dependence is the diamond. Furthermore, if we apply the principles of\cite{fsb} this empty diamond state appears to be the {\it maximum} entropy state of the diamond, so that {\it localized excitations in the diamond reduce the entropy}.  Here we have to be careful and note the crucial role played by the c.c. in this discussion.

In Jacobson's derivation of Einstein's equations as the hydrodynamics of the area law for entropy, the c.c. was not a part of the hydrodynamic equations, and so should not be thought of as an energy density, particularly not that of some low lying state.  Instead it's the parameter that regulates the relation between the asymptotics of proper time and area, the two invariants of causal diamonds, as these two quantities go to infinity.  

For negative c.c. the area goes to infinity at finite proper time, the conformal boundary is time-like. We need to define a limiting procedure to define evolution on the time-like boundary. It has been known for almost three decades that this procedure is renormalization in a boundary QFT.  Our empty diamond state is the pure vacuum state of that CFT, and the Hamiltonian in asymptotic time is gapped.  The Hamiltonian belongs to a continuous conjugacy class in the conformal group, which is isomorphic to the space of time-like geodesics on AdS space. 
However, it is {\it not} the analog of the bulk propagation in proper time along those geodesics for time intervals shorter than $\pi R_{AdS}$.  Instead, propagation in proper time is given by the embedding maps of the Tensor Network Renormalization Group\ (TNRG)cite{ev}\cite{tbwfads}, which act on finite dimensional nodes of a sequence of lattice approximations to the boundary CFT.  For these systems, the task of making flows along different geodesics compatible on overlapping causal diamonds is equivalent to finding a version of the TNRG that is invariant under a discrete subgroup of the isometries of hyperbolic space\cite{happy}.  This makes it clear that in QG, our Hilbert Bundle is over a discretization of the space of geodesics.  

In contrast, for non-negative c.c. the empty diamond state in QG is highly impure, with entropy going to infinity as the c.c. goes to zero. This is obvious from the GH entropy formula, but also from thinking about Minkowski space as the central node in a tensor network for AdS/CFT, representing the maximal area surface on a diamond whose area goes to infinity with the AdS radius, slightly slower than $R_{AdS}^{d-2}$. One can think of this as the Polchinski-Susskind ``arena"\cite{polchsuss}.  

It then follows from\cite{fsb} that localized excitations inside a diamond for non-negative c.c. or small diamonds in AdS, decrease the entropy.  This is manifest in the Schwarzschild dS entropy formula, which for small black hole mass reads (in $4$ dimensions)
\begin{equation} S = \pi (R/L_P)^2 - 2\pi R M + 2\pi (M L_P)^2  . \end{equation}  This formula was the inspiration for\cite{bfm}, the BFF model.

One point that should be clear from the above discussion is that the BFF model is NOT an example of {\it static patch holography}. It is a covariant model in the sense that it is a regularized Hilbert Bundle over the space of time-like geodesics on dS space. The Hilbert Bundle formulation of QG is a special case of the idea of non-isometric embedding. The consistency conditions/connection on the bundle ensure that causal evolution along any given geodesic properly accounts for all of the information in the space-time. 

To be more precise, the space of causally connected time-like geodesics on $dS_4$ space is the coset space $SO(1,4)/R\times SO(3)$ .  We can form a lattice in this space by taking pairs of geodesics whose overlap contains a causal diamond with maximal area $4\pi K L_P^2$ as furthest neighbor points, and move inward discretely until we have completely overlapping Hilbert spaces. The cut-off size $K$ is related to our UV cutoff on the CS CFTs Our ``bundle" is a countable set of finite dimensional Hilbert spaces, in each of which the dynamics are the same, and the initial conditions are related by discrete elements of $SO(1,4)$.  
The BFF model for dS space is based on a combination of\cite{bfm} and\cite{tbwflm}. The second of these references used a quadratic fermion modular Hamiltonian $K(t) = \sum_{i,j = 1}^{(t/L_P)^2}  \psi^{\dagger}_i K_{ij} (t) \psi_j $ for the causal diamond at FRW time $t$ along any geodesic in the flat FRW cosmology with $a(t) = \sinh^{1/3} (3t/R) $ .  $R$ is determined by stopping the growth of the number of fermionic oscillators when $3t \sim R$ 
Wigner's theorem on random Hermitian matrices then tells us that 
this model will approach a collection of cutoff $1 + 1$ dimensional Dirac fields when $t \gg L_P$.  The scaling laws of the CFT reproduce those of the cosmology.  This model thus realizes the CS ansatz for this asymptotically dS cosmology. The cutoff might be determined by making a judgment about when Wigner's semi-circle approximation is a good enough approximation to the spectrum of a random matrix and where the edge of the semi-circle is as a function of $t$.  However, since this is a physics paper, perhaps one should just leave this question to be determined by experiment.  

To relate these fermion fields to the geometry of the maximal area surface on the diamond, we parametrize them as $\psi_{ij}^a (z)$. $a$ is a two component spinor label and the $ij$ indices are now anti-symmetric and run up to the value indicated by the CS ansatz.  The $\psi^a_{ij} (z)$ are real Grassmann variables and their conjugates $\psi^{a\ kl} (z) $ complete them to form a basic on the Hilbert space .  Later we will implement the UV cutoff by making $z$ live on a finite lattice on the interval $[0,\pi]$.  These fields are in one to one correspondence with eigenspinors of the Dirac operator of the two sphere, with a fixed eigenvalue cutoff, which has been proposed\cite{tbjk}\cite{fuzzyspinors} as a general way of fuzzifying Riemannian geometry.

In previous work on these models, we've added a marginally irrelevant current-current interaction to the modular Hamiltonian, whose purpose was dynamical.  It was supposed to implement fast scrambling and lift the degeneracies of the integrable Dirac spectrum.  Instead, in this paper, we'll supplement the time evolution operator with a time dependent symmetry transformation of the above density matrix.  This is a relevant perturbation of the TDMF, but since it leaves the density matrix invariant, the semi-classical calculations of Carlip and Solodukhin cannot detect it. Since the unitary symmetries on the Dirac fields act like a fuzzy version of area preserving maps on the 2 sphere, this action fast scrambles information.  If the time dependence of the unitary is sufficiently chaotic, we will have chaotic behavior even though the density matrix itself has regularly spaced eigenvalues.  Level repulsion of eigenvalues and a time independent Hamiltonian are required to produce a ramp in the spectral form factor.  It's not clear that such a ramp has any meaning in dS space, but it is certainly necessary for black holes.  A very small current current interaction (in the presence of a UV cutoff) can produce such a ramp.  In the appendix we'll mention another perturbation of the model that could have this effect.  For the remainder of this section we'll just work with the time evolution operator
\begin{equation} H(t) = (t + L_P)^{-1} [L_0 (t + L_P) - L_0 (t) + h(t)] + H_{out} (t) . \end{equation}  $h(t)$ is a randomly chosen element of the Lie algebra of the $U(N)$ group that leaves $L_0 (t + L_P)$ invariant and $H_{out} (t)$ acts on the tensor factor of the Hilbert space that describes regions outside the current causal diamond.  When the number of fermions reaches the CS number appropriate for dS space, $H_{out} = 0$ and we simply continue the evolution with a fixed $L_0$ and a time dependent element of its symmetry group.

\subsection{The Connection on Hilbert Bundles}
Above we've discussed an ansatz for the density matrix of a generic causal diamond in the state of the quantum gravity system that corresponds to empty dS space, with fixed radius $R$.  We also discussed a set of unitary embedding maps from the finite dimensional Hilbert space of one causal diamond into the next one in a variety of nested sequences of diamonds corresponding to nested proper time intervals along a particular time-like geodesic.  At each instant of time, these must be supplemented by a unitary transformation on the tensor complement of the larger of the two diamond Hilbert spaces in the full finite dimensional Hilbert space of dS space. The basic idea for determining this ``out of diamond" transformation is that it must be consistent with the time evolution along other geodesics.

Let's synchronize all geodesics that are related by elements of $SO(1,4)$ that preserve time orientation, on some common time slice $-T$ in global coordinates.  For a given pair of geodesics and a proper time interval $[- T, -T + t]$ the causal diamonds along two different geodesics will have an overlap region, which will contain a maximal volume diamond $D_{12}$.  Our ansatz tells us what the density matrix in that diamond is, and this is consistent with time evolution along a geodesic that goes from the past to the future tip of that diamond.  So these consistency conditions determine the unitary evolution outside one geodesic's current diamond, in terms of the evolution along geodesics that are, at that time, space-like separated from it.  The mathematical language that goes with this construction is ``time evolution in a Hilbert bundle over the space of time-like geodesics in dS space".  The consistency conditions on overlaps are the connection on the bundle.  We've made the notion of ``discrete bundle" that we are using here more precise in terms of a lattice on the space of geodesics  The Hilbert bundle formulation of Quantum Gravity is a realization of Wheeler's ``many fingered time" and is a special form of a {\it non-isometric embedding}\cite{noniso}.  The quantum information in space-time is segregated locally, as in QFT, but by keeping it in separate Hilbert spaces until it actually comes into causal contact, we avoid the problem of over-counting states pointed out in\cite{thooft}.  

Our consistency conditions can be satisfied, at least in a coarse grained way, for a generic state in the ensemble corresponding to empty dS space, because of the huge invariance group of the density matrix we have postulated for each diamond, and the fact that the time evolution is time dependent TDMF.  TDMF maps the invariance group of a smaller diamond into that of the next larger one.  In terms of the bilinear matrices $M_i^j$, made by contracting together indices of the spinor and anti-symmetric tensor, this invariance group is the fuzzy approximation to area preserving maps.  So when considering the overlap between two diamonds, we just have to pick out the right number of fermion fields from the total in order to choose the degrees of freedom that belong to the overlap.  The actual geometry of the two sphere comes into play only when determining which subset of fields is allocated to the overlap with which set of neighboring geodesics.  It is a property of the bundle rather than of the dynamics on an individual fiber, which is invariant under volume preserving maps.

Invariance under volume preserving maps is part of the explanation for the fast scrambling property of the de Sitter horizon.  Nothing about the dynamics on geodesics is local in any set of coordinates on $S^2$.  However, the dynamics of cutoff free fields is integrable.  The evolution by time dependent elements of the symmetry group scrambles information in a non-local way on the spherical horizon.  The evolution of classical perturbations tells us that the time scale for this evolution is of order $R$ and that the system scrambles completely in a time of order $R {\rm ln} (R/L_P)$.  Although an evolution with the free Dirac Hamiltonian of the complete set of fermions would be completely integrable, a time dependent evolution by elements of the symmetry group of the density matrix can be as chaotic as we wish for all observables that are not invariant under the symmetry.  The spectral form factor of the density matrix will not be a good guide to this sort of chaos.  

The conclusion stemming from this discussion of the Hilbert bundle formalism for the dynamics of an eternal dS space is the following.  Once we have made sure to satisfy all the consistency conditions of the bundle, we can follow the dynamics in a single Hilbert space.  There are two, time reversed, evolution operators, corresponding to whether we choose nested causal diamonds with the same far past point $[-T, t]$ or far future point $[t, T]$.  We can also choose to look at the nesting formed by the intersection of a given diamond and its time reflection, which is appropriate for thinking about the limit of dS space that defines a scattering matrix in Minkowski space.  All of these are depicted in Figure 1.
\begin{figure}[h]
\begin{center}
\includegraphics[width=01\linewidth]{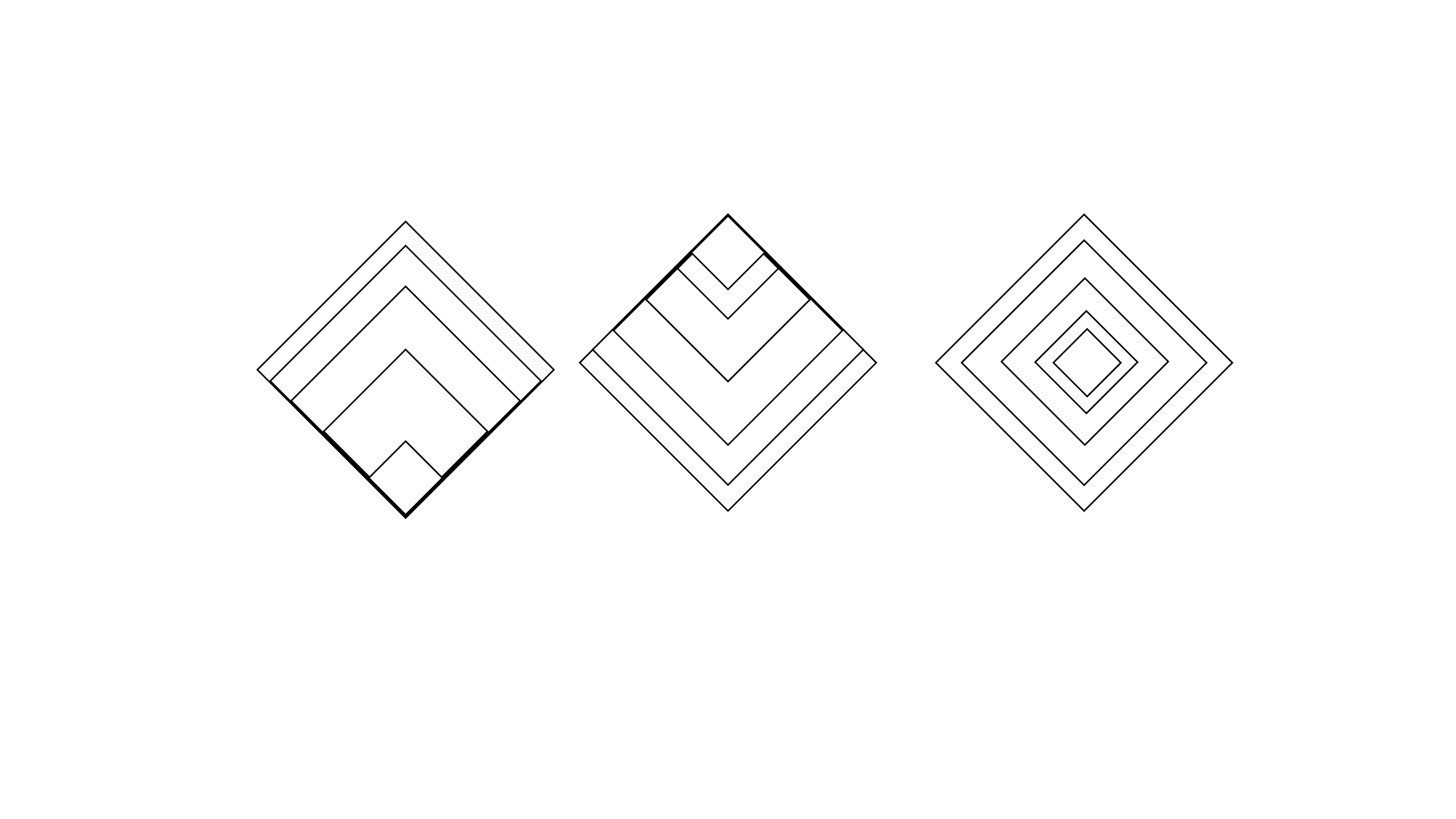}

\caption{The Nested Causal Diamonds of Past, Future and Scattering TDMF.} 
\label{fig:nested}
\end{center}
\end{figure}

The above rules for time evolution are enough to guarantee that generic states in the ensemble defined by the empty dS density matrix ansatz, will also satisfy the consistency conditions of the Hilbert bundle, at least in a coarse grained manner.  The extent to which the conditions are satisfied as pure quantum state identities has not been determined.  It's not clear that there's any test, mathematical or experimental, that one could make, to determine if they have to be satisfied.  The states that we have access to in experiments are not generic states in the dS Hilbert space\cite{thooft}\cite{ckn} and make up only a tiny fraction (by entropy!) of those generic states. 

In any case, our primary interest is in quantities that are amenable to detection by an object that approximately obeys the rules of QFT.  B. Fiol\cite{bfm} invented the basic technique for describing such states in terms of the variables $\psi_{ij}$ that we have defined.  The basic idea is to define states such that the bilinears $\bar{\psi}^{ij} \Gamma \psi_{jK}$ vanish for $1 \leq i,j \leq E$ and $E + 1 \leq K \leq N$ in the initial state of some large diamond in the symmetric scattering nesting of diamonds.  Here we assume $E \ll N$ .  We can also insist that $E = \sum E_i$, with the off diagonal matrix elements between different blocks also vanishing.   Using the two facts that the time scale for evolution in a diamond of size $N$ scales like $1/N$, and the fact that many degrees of freedom in a large diamond in the scattering nesting are ``left behind" in the smaller diamonds, we can prove that $E$ is conserved on time scales of order $N$, up to amounts of order $1/N$.  Thus, the final state is also constrained, but the number of diagonal blocks and the individual $E_i$ values can change.  This begins to smell like particle scattering.   

When we allow $E$ to approach the size of a diamond, this analysis breaks down.  The system is now far from equilibrium.  Since it is a fast scrambler it will quickly approach its equilibrium state.  That is still a highly constrained state of the much larger diamond but it can no longer be interpreted in terms of localized particles because it uniformly fills the sphere.  So we've described a system with an approximately conserved quantum number that becomes exactly conserved if we take the limit in which the Hilbert space dimension is taken to infinity at infinite time.  If the condition $E \ll N_{\diamond}$ persists down to small values of $N_{\diamond}$, the transition amplitudes look like small disturbances on a large sphere in the past propagating to small disturbances on a large sphere in the future {\it i.e.} scattering amplitudes.  If the inequality fails at a large value of $N_{\diamond} \equiv R_s / L_P$ , then we get a large causal diamond, which acts like an equilibrium system with a large value of the conserved quantum number, scaling like $R_s / L_P$.  The statistical probability of a small block breaking off of this subsystem and propagating on its own in the future can be estimated by the number of off diagonal blocks that have to be set to zero and is of order $e^{- k n R_s /L_P}$, where $n$ is the size of the block.  So it is not crazy to say that this system also describes particle scattering that can create black holes.  

More precisely it is analogous to scattering of ``jets of energy".  Using the interpretation of the invariance group of the fermions as area preserving mappings, we can think of the constraint on states as a ``fuzzy" version of the vanishing of the set of q-bits in an collection of angular rings surrounding areas where the diagonal blocks are non-zero. 
In this interpretation we should think of a ``pixel" version of the space of functions on the sphere, in which we make the closest approximation that we can with maximum angular momentum $N$ to a function that vanishes everywhere outside a small region, and use a basis composed of such functions.  The vanishing of traces of products of two different off diagonal blocks shows the non-overlap of the region in which they exist.  We can then follow these annuli through nested diamonds to get a picture of local propagation of the jets through space-time.

In the ``scattering" version of nesting we have processes that look like particle (more properly jet) scattering amplitudes as long as $E \ll N_{\diamond}$.  If this condition continues to hold down to $N_{\diamond} \sim 1$ then we have something that looks like a local QFT vertex with some number of particles coming in and some generally different number coming out.  The approximately conserved local quantum number $E$ should obviously be identified with the energy carried by those particles, in units of the dS temperature. So as long as this is small compared to the Planck mass, our model looks like field theory down to the Planck scale.  It's extremely important to note that what looks like the insertion of a local operator in the QFT description of these diagrams, is just a description of a restricted set of processes for a particular class of constrained low entropy states.  These ``operators" do not act on most of the Hilbert space and they cannot act an arbitrary number of times even on the restricted Hilbert space of the small diamond in which they appear.  

This is also true for ``operators dressed to a detector on a geodesic".  From the point of view of the BFF model these correspond to operators that act only on a particular subset of blocks of a block diagonal matrix, during the period of time in which that subset of blocks interacts only weakly with the majority of the degrees of freedom in the system.  This restricted class of operators is, by construction, mostly insensitive to what is happening to those majority q-bits.  Furthermore, the time scale over which the local description of these blocks as systems independent of the majority is a good approximation is designed to be short compared to interactions of the majority q-bits among themselves, {\it according to a clock located on the detector}.  We have argued and will argue again, that model independent properties of physics in dS space suggest that this should be a property of any good quantum model of the system.  

The lesson we can take from this model is that a detector localized on a geodesic has to be thought of as one of the small blocks in the initial state at some finite time.  We can follow its evolution, and there may be a long period in which it interacts only with other small blocks that enter into the same scattering causal diamond as it does.  This will be determined by the way in which the constraints on the initial state evolve into the subsystems on which the ``scattering" time evolution operator acts, in the particular fiber of the Hilbert bundle in which the detector is at rest.  It can then detect interactions between other much smaller blocks and build a local QFT Hamiltonian the describes them, though it will also encounter long range Newtonian forces\cite{tbwfnewton} coming from virtual switching on and off of the off diagonal matrix elements between blocks.  The only connection between this Hamiltonian and the fundamental modular Hamiltonian $K$ of dS space is
\begin{equation} \langle K \rangle_D = \langle K \rangle_0 - 2\pi R \langle H_D \rangle_D . \end{equation}  This implies that the time sense of modular flow is opposite to the flow of time on the detector, for that interval of time that the detector experiences time independent physics.  

This ``scattering" picture of local dynamics in dS space is designed to make the limit of vanishing c.c. transparent.
In\cite{fuzzyspinors} we will showe that exactly the same picture of finite causal diamonds in Minkowski space follows from trying to move the asymptotic Awada Gibbons Shaw (AGS)\cite{ags} algebra in from the conformal boundary to finite causal diamonds.  The difference between Minkowski and dS space is in the relation between the limit of infinite proper time and boundary area for diamonds.  In dS space the area stays finite as the proper time goes to infinity, while in Minkowski space the two go to infinity in tandem.  Local excitations in the dS system are transient low entropy states and the long time dynamics is chaotic time dependent evolution under the symmetry group of the density matrix.  In the appendix we'll speculate that the time averaged dynamics looks like a $1 + 1$ dimensional large $N$ gauge theory on the stretched horizon.  By contrast, in Minkowski space the dynamics of the bulk of the degrees of freedom is frozen and in $d > 4$, and for finite energy, a unitary scattering matrix for bulk particles emerges.  In $d = 4$ or at infinite energy we have only the analog of a locally normal state on a direct limit of finite dimensional operator algebras.  

\subsection{Summary}
The original holographic model of dS space\cite{tbwfds}\cite{tbwflm}\cite{bfm}\cite{hilbertbundles} does not have a time independent Hamiltonian.  Time evolution can be described by two time dependent analogs of modular flow in AQFT, which are time reverses of each other, or in terms of a combination of the two into a kind of finite time scattering theory appropriate for taking the limit of Minkowski space-time.  The latter formulation is the one most closely related to the kind of ``dS quantum theory" that has been discussed in recent papers, once we make sure that all the consistency conditions of the Hilbert bundle formulation are satisfied and consider the unitary evolution on a single Hilbert space.  The time dependent modular evolution describes time intervals shorter than $R$ when a detector cannot be in causal contact with all of the q-bits in the Hilbert space.  On time scales longer than $R$ it is supplemented by a time dependent transformation by the symmetry group of the density matrix, which implements fast scrambling on a time scale $R {\rm ln} (R/L_P)$.  Local physics on the detector is described by a scattering theory, which we have argued looks like an effective QFT that breaks down when the energy entering a causal diamond reaches the threshold for black hole formation.  That QFT will lead to an effective Hamiltonian QM for local operators along the detector world line, which might be time independent to the extent that the physical world line remains a geodesic in dS space.  That Hamiltonian is connected to modular Hamiltonian of dS space only by a constraint that makes modular flow and proper time evolution along a detector world line have opposite senses.  The local Hamiltonian acts on only a tiny subset of the variables of the system, which exist as independent systems only for a finite time.

\section{OTOCs and the Limits of Time Independent Quantum Mechanics in dS Space}

All the recent papers\cite{dsshock} that attempt to calculate OTOCs in terms of shock wave solutions in dS space rely on the formalism of\cite{clpw}.  This formalism is inconsistent with the assumption that the system has a finite number of states, since it postulates a detector Hamiltonian with an unbounded spectrum.  This leads, for example, to the inclusion of shock wave solutions that destroy dS space in\cite{yingdaniel}. The problems with re-summing the eikonal series also stem from including shock waves in the calculation that should be forbidden in a model of dS space based on the hypothesis of a finite dimensional Hilbert space.  From the earliest days of the conjecture\cite{tbwfds} that dS space had a finite dimensional Hilbert space, it was apparent that this could only be true if one restricted classical solutions to those which are future asymptotically dS.  The unbounded spectrum of the Hamiltonian postulated in\cite{clpw} forces one to include solutions that violate this assumption.  

The most important issue with the formalism proposed in\cite{clpw} is that the issue of gauge invariance is approached by ``dressing operators to a detector traveling along a geodesic in dS space".  This ignores the original holographic arguments of\cite{thooft}, which indicate that only a fraction $S^{\frac{d-1}{d}}$ of the entropy in a causal diamond can be modeled in terms of QFT.  The rest takes the form of mysterious horizon degrees of freedom, whose microscopic dynamics is not described by local QFT (although their hydrodynamic averages are\cite{ted95}).  A local detector does not have enough q-bits, let alone semi-classical q-bits, to measure most of the quantum information in dS space.  The Schwarzschild de Sitter entropy formula shows us that a localized object in dS space, with static energy $E$, corresponds to a constrained subspace of the Hilbert space, with a large entropy deficit $2\pi E R$.  

The authors of\cite{clpw} also treat the detector as an elementary system, which would imply that quantum fluctuations of its position make it impossible to localize on a geodesic for longer than $R {\rm ln} (mR)$.  This was presumably just a simplification.  Even if the detector is a complex object with many semi-classical q-bits, Gibbons-Hawking radiation impacts will transport it out to the horizon in a time that's power law in the radius $R$. 

In the model we've described above, the detector, of mass $m$, is created at some initial time $-t$.  It does not make sense to assume that it traveled along a geodesic for an infinite amount of proper time, because of the larger of the quantum fluctuations of its center of mass, or the random fluctuations in its semi-classical c.m. position induced by collisions with radiation from the horizon.  

It is only for a truly composite detector, whose c.m. motion is decohered by its internal constituents, and only because the random walk time to the horizon scales like a power of $R$, while the time advances observed in\cite{dsshock} become important on timescales logarithmic in $R$, that one might imagine that there is a long enough proper time period for which the detector's observations can be described by time independent quantum mechanics, for those calculations to be relevant. For such a detector, what is relevant is not whether it stays on any given mathematical geodesic, but how long the classical trajectory of its c.m. can stay in a given causal diamond.  During that period, readings on its internal clock can be translated into geodesic proper times.  The recoil effects discussed in many of the papers in\cite{dsshock} are artifacts of referring everything to a mathematical geodesic fixed in advance, and of the fact that geodesics in dS space diverge from each other exponentially rapidly.  

The violations of the KMS condition found in\cite{dsshock} and the ``time advance" which leads to apparent unphysical behavior of the OTOC are signatures of the fact that the local gravitational Lagrangians used in the calculation are not good microscopic descriptions of the quantum mechanics of the horizon q-bits.  Operators ``dressed to the detector" probe only a small fraction of the entropy of the model and their evolution is described by an effective QFT that summarizes scattering events. The only relation between the Hamiltonian of this QFT and the fundamental modular Hamiltonian of the model (which determines the state) is that QFT energy causes a deficit $2\pi R E$ in $\langle K \rangle$.  This implies that the time sense of QFT evolution is opposite to that of $e^{-i Kt/(2\pi R)}$.  Since the two operators are otherwise unrelated, the KMS condition is not expected to hold.

\subsection{Why Does the Shenker-Stanford Calculation Work?}

The arguments in\cite{dsshock} were based on the famous work of Shenker and Stanford\cite{ss} in the AdS/CFT correspondence.  These authors showed how to compute chaotic OTOCS in strongly coupled QFTS in terms of gravitational shock waves.  There are major differences between their calculation and those of\cite{dsshock}.  It is based on a fundamental model of quantum gravity in AdS space, which has a time independent Hamiltonian because AdS has a time-like asymptotic boundary.  The state of the system is a thermal state with the same Hamiltonian, so the KMS condition must be satisfied.  The only thing that resembles the kind of puzzle we have with dS space is whether the EFT calculation is giving a proper account of the dynamics of the degrees of freedom on the black hole horizon.  Here, the tensor network picture of large AdS black holes and a proper unpacking of what Shenker and Stanford call "the scrambling time" helps to clarify things.  In the tensor network model of a CFT, which is nothing but a lattice approximation to the CFT, the horizon of a large AdS black hole is a lattice of fast scrambling systems, each of which represents a region of the black hole interior that's of order (a bit less than) $R_{AdS}$ in size.  The scrambling time in the Shenker-Stanford calculation has a piece that is logarithmic is $R_{AdS}$ and then another piece the reflects the expected ballistic transport of information in the boundary QFT.  When the Schwarzschild radius is much larger than the AdS radius, the second piece dominates.  Calculations of OTOCS for localized operators indeed show a butterfly velocity, characteristic of systems with ballistic transport.  Fast scramblers do not have butterfly velocities: propagation of information knows nothing about geometrical distance.  It proceeds by an infection model as if each q-bit has couplings to a finite number of all the other ones, regardless of geometrical distance.  In the BFF model this coupling comes through the time dependent volume preserving map that exchanges fermions with each other.  Above we performed a crude calculation of shock wave scrambling on the stretched horizon of a Schwarzschild black hole in flat space.  The piece of the Stanford-Shenker ``scrambling time" that behaves as ${\rm ln} (R_{AdS}^{d-2} /G)$ can be accounted for by a similar contribution in AdS scattering.  Classical shock wave calculations on the horizon give sensible answers for operators that measure properties of the horizon.  The operators studied in\cite{dsshock} are detecting properties of a low entropy metastable subsystem.  We've argued that the peculiarities observed in those calculations are related to improper idealizations of the notion of a detector in dS space and the relation of its dynamics to the dynamics of most of the q-bits of the system.

\section{Conclusions}

The original holographic model of dS space is compatible with unitarity, causality and the assumption that eternal dS space is described in a finite dimensional quantum Hilbert space.  It does not have a time independent Hamiltonian, and although its infinite time amplitudes can be described as ``single patch holography", it is best thought of as a bundle of quantum Hilbert spaces over a discretized space of time-like trajectories on the underlying space-time.  Only a tiny subset of the amplitudes have an approximate description in low energy effective field theory, and the low energy effective Hamiltonian has little to do with the modular Hamiltonians that determine the empty dS state, and the state of most of the q-bits on any macroscopic causal diamond along the trajectory of a physical detector.  

A physical detector is a localized subsystem containing many semi-classical q-bits, which obey the laws of classical statistical mechanics and have small fluctuations. It must be built from variables that approximately obey the laws of QFT.  Therefore, its Hamiltonian is determined by the small subset of dS amplitudes that are well approximated by QFT amplitudes.  To the extent that the detector trajectory remains a dS geodesic for some period of time $\Delta t$, its effective Hamiltonian may appear time independent. $\Delta t$ can be polynomial in the dS radius if the detector is a large complex object whose c.m. behaves like a classical statistical particle subject to Brownian collisions with GH particles.

The calculations in\cite{dsshock} were based loosely on the model of dS space proposed in\cite{clpw}, which was guessed based on certain developments\cite{LLW} in AdS/CFT. It has become common to say that low energy effective field theory calculations and models that pretend to be models of quantum gravity but violate basic principles are ``in the swampland".  The correct conclusion from the calculations of\cite{dsshock} is that models of dS space that postulate a time independent Hamiltonian that operates both on the detector and the horizon q-bits are in the swampland.   The model first proposed in\cite{tbwfds}, whose updated version was reviewed here, is not.  

The validity of QFT calculations in models of quantum gravity has been abstracted from calculations of boundary correlation functions.  This has been combined with our experience that local QFT gives a good description of all known local experiments to give the impression that we should trust QFT more broadly as an approximation to models of quantum gravity that have not yet been tested by more reliable methods.  The results of\cite{ckn} show that the experimental evidence does not justify this assumption, and is consistent with the contention\cite{thooft} that most of the entropy in a large causal diamond is not well described by bulk QFT.  This was the original basis for the idea of the holographic principle.  Once one gives up the idea that the Hamiltonian is an integral of a local density, it is impossible to make a time independent Hamiltonian consistent with strict locality.  This is quite evident in the formulation of AdS/CFT in terms of Quantum Error Correcting Codes/Tensor Networks. Local time evolution (on scales larger than the AdS radius) is defined in terms of the entangling maps of the Tensor Network Renormalization Group\cite{tbwfads} rather than the CFT Hamiltonian.  So the time independent QFT Hamiltonian derived from boundary correlation functions in the low energy limit is not the operator that evolves most of the degrees of freedom of the system in the proper time along a geodesic in a causal manner.  This does not affect the calculations of Shenker and Stanford, which involve only boundary correlators.

The dS system is entirely different.  There is, in the BFF model, a time independent modular Hamiltonian for eternal dS space, which describes a typical state of most of the degrees of freedom.  The QFT Hamiltonian is calculated from the approximate amplitudes of highly constrained states to propagate from the past to future boundaries in a time of order.  It gives only hydrodynamic information (quasi-normal modes) about what happens on time scales of order $R {\rm ln} (R/L_P)$, and has no connection to the modular Hamiltonian.  On a more fundamental level, the time evolution operator in the underlying model is time dependent on all time scales.  Some idealized detectors that have a semi-classical collective coordinate that can travel on a dS geodesic for a long time, can experience time independent local physics described by the QFT Hamiltonian.  Since this is not the same as the modular Hamiltonian that describes the state of most of the degrees of freedom, there is no argument that the correlators should satisfy the KMS condition.  Indeed, because the time independent correlators of local operators on the detector world line can be defined only for a finite time, any argument that depends on analytic continuation is also invalid.  
The relation between local energy and entropy deficit, which is the only clear connection between the local Hamiltonian and the fundamental one, implies that local time evolution and modular flow by the fundamental Hamiltonian have and opposite time sense. This explains the time advance seen it the OTOC computation.

There is a final set of remarks that is worth making for those readers who are skeptical of the BFF model.  The idea of time independent Hamiltonian evolution in quantum gravity has only been justified in asymptotically AdS space-times, where the conformal boundary is a time-like surface.  Even there, the tensor network/error correcting code framework for understanding local physics in AdS space, shows that the global time evolution does not respect the notion of local causal diamonds.  This is also evident in the formulae for local fields in terms of boundary operators.  All of the evidence points to the conclusion\cite{thooft}\cite{ckn}\cite{weinberg} that the overwhelming majority of q-bits on the surface of a causal diamond do not obey the dynamics of local QFT.  The notion of ``operators dressed to a detector on a geodesic", which was used to construct the formalism suggested in\cite{clpw}, and motivates the calculations in\cite{dsshock}, is based on the assumption that local measurements {\it can} access all of the quantum information in dS space.  If one removes the section on the BFF model from the current paper, it can be taken as a critique of that assumption.  The purpose of the BFF section was to remind readers that there's an older model of dS space that has always tried to deal with the dynamics of the majority of the q-bits, and recognize the local excitations as the low entropy constrained states that they are. 

\section{Appendix A}

In this speculative appendix we will try to make contact with some tantalizing results of Susskind\cite{lennydssyk}, who claimed that a certain limit of a model of $dS_3$ was equivalent to the 't Hooft model of large $N$ QCD on Rindler space.  Susskind begins from a model with a time independent Hamiltonian and assumes a maximally uncertain density matrix for $dS_3$, which is certainly different than the BFF model.  He also claims that the 't Hooft model is the emergent model of local flat space physics in $dS_3$.  We do not agree with those claims.

Instead we believe that an effective time independent model is derivable from the BFF model by taking the long time limit $t \gg R {\rm ln} (R/L_P)$ of the stretched horizon physics in any number of dimensions.  That model is a cutoff $1 + 1$ dimensional $SU(N)$ gauge theory, coupled to massless fermions in the rank $d - 2$ totally anti-symmetric tensor representation.  The gauge kinetic term comes from integrating out high momentum fermion modes near the UV cut-off of the model.  Thus for $d > 3$ the 't Hooft coupling scales like an inverse power of $N$.  The $U(N)$ symmetry we have discussed so far in the BFF model is a global symmetry.  In order to justify this claim we have to explain why it is local along the one dimensional line, and why it is gauged. The first claim is somewhat speculative, and we give two arguments below.  The projection of only singlet states is a consequence of our assumption that the long time dynamics consists of a random sequence of $U(N)$ symmetry transformations.  The compactness of the $U(N)$ gauge group and the ergodic theorem then tell us that in long time averages, only invariant correlators survive.  If we accept the claim that the symmetry is local in space then it must be a gauge theory in temporal gauge after time averaging.  The gauge group is not associated with vector particles that propagate into the bulk for $d > 3$, and in the BFF model it always has to do with times long after all local excitations of dS space have been reduced to rare low entropy fluctuations which do not show up in the long time average.  

The key speculative step in our argument is that the $U(N)$ symmetry of our model should actually be local.  One argument for this is the origin of the $1 + 1$ CFT as a limit of a random time dependent bilinear fermion Hamiltonians\cite{tbwflm}. Since the basis in which the Dyson-Wigner random matrix is diagonal is changing randomly in time, there is no unique definition of the spatial coordinate on the stretched horizon.  The time coordinate is defined by proper time along a bulk geodesic.  So we're really doing redefinitions of the fermion fields that mix up spatial points.  Within the realm of cut-off CFT we can implement this by writing a lattice gauge theory of massless fermions in temporal gauge.  Time independent gauge transformations are simply symmetries of the system.  We do not impose Gauss' law or include an electric field term in the Hamiltonian.  The gauge group is $U(N)$ with $N$ determined by the Carlip-Solodukhin rule.  The gauge fields change randomly in time to keep the Hamiltonian invariant, but this costs no energy since there's no electric field term. In $d$ dimensions the fermions transform in the rank $d - 2$ anti-symmetric tensor representation.  

The second argument that the $U(N)$ symmetry group should be local comes from the literature on {\it corner symmetries}, symmetries of embedded submanifolds like causal diamond boundaries, in Lorentzian manifolds\cite{corner}. For boundaries of causal diamonds, the corner symmetry is the semi-direct product of diffeomorphisms of the maximal volume surface with translations in the two normal directions and $SL(2,R)$ in the tangent space at a point.  Our diamonds have fixed volume and fuzzified quantum geometry so the remnant of the classical diffeomorphism group is just $U(N)$.  $SL(2,R)$ is broken by fixing the time coordinate in terms of the geodesic proper time and so we are left with space-time dependent $U(N)$ transformations.  This again suggests that our time independent density matrix should be invariant under spatially dependent $U(N)$ transformations.   

Finally we approximate the lattice theory by a continuum QFT with a cutoff in spatial momentum, as we've done in the bulk of the text.  In integrating out the fermion modes on the lattice we will generate relevant operators involving the gauge field, which means a gauge field kinetic term with gauge coupling of order the cut-off scale multiplied by the inverse Casimir operator of the fermion representation.  

The spectrum of all of these models is easy to compute.  They all have a singlet massive photon coming from the Schwinger mechanism for the $U(1)$ part of the gauge group.  The mass of this particle is $O(1)$ in units of the UV cutoff, for all $d$.  In addition, for each of the singlets that we can make from traces of fuzzy k-form bilinears there is an 't Hooft like meson equation, with a string tension that scales like $N^{3 - d}$ .  These ``particles" propagate only in the stretched horizon region and have no bulk meaning.  They are features of the long time averaged dynamics of eternal dS space.

\section*{Acknowledgments}

The author would like to thank P. Draper, W. Fischler, Y. Zhao, and D. Harlow for numerous conversations that helped him to understand what was going on in this confusing subject.  He'd also like to thank Jiuci Xu for pointing out a mistake in an initial draft. He'd like to reprimand Gemini for continuously leading him down false paths and lying about the properties of explicit formulas. Claude, on the other hand, has been a useful tool, especially in refining the section on shock wave calculations in SdS space. Finally, this paper was written while I was on sabbatical at the Center for Theoretical Physics at MIT - a Leinweber Institute. I'd like to thank the staff and members of the Center for the stimulating scientific atmosphere they've provided during my visit.  The Rutgers NHETC is partially supported by DOE grant  DE-SC0010008.

\end{document}